\documentclass[conference]{IEEEtran}
\IEEEoverridecommandlockouts
\usepackage{cite}
\usepackage{amsmath,amssymb,amsfonts}
\usepackage{algorithmic}
\usepackage{graphicx}
\usepackage{textcomp}
\usepackage{xcolor}
\def\BibTeX{{\rm B\kern-.05em{\sc i\kern-.025em b}\kern-.08em
    T\kern-.1667em\lower.7ex\hbox{E}\kern-.125emX}}

\usepackage{afterpage} % nämä olen lisännyt
\usepackage{algorithm}
\usepackage{booktabs}

\begin{document}

\title{PACS: Pairwise Architecture-Aware Synthesis of Clifford Circuits from Tableaus\\
\thanks{}
}

\author{\IEEEauthorblockN{Lauri Vuorenkoski}
\IEEEauthorblockA{\textit{Department of Computer Science} \\
\textit{University of Helsinki}\\
Helsinki, Finland \\
lauri.vuorenkoski@helsinki.fi}}

\maketitle

\begin{abstract}
Clifford circuits are an important part of many quantum algorithms and quantum error correction, and making them as compact as possible is essential for reducing errors on current hardware. Most algorithms for synthesizing Clifford circuits from Clifford tableaus assume a fully connected device, so their output must be routed to the target architecture afterwards, which adds many CNOT gates. We present a new architecture-aware algorithm (Pairwise Architecture-aware Clifford Synthesis, PACS) that synthesizes a Clifford tableau directly into a circuit that uses only CNOT gates allowed by the connectivity graph of the device. The algorithm disentangles the qubits one at a time, reducing each stabilizer row and its destabilizer row simultaneously, column by column, using decision rules based on a classification of column types. We benchmarked it against six existing algorithms on square-lattice architectures with 4 to 100 qubits. Our algorithm produced several times fewer CNOT gates than architecture-agnostic algorithms combined with routing, and 26--27\% fewer than the previous state-of-the-art architecture-aware algorithm, while running significantly faster. The previous algorithm retained a slightly lower CNOT depth.
\end{abstract}


\section{Introduction}

Clifford circuits are quantum circuits composed solely of Clifford operators. They are also known as stabilizer circuits. Clifford operators are the unitaries that map the Pauli group to itself under conjugation. Every Clifford operator can be constructed, for example, from the gate set consisting of the Hadamard ($H$), phase ($S$) and CNOT gates.

A notable feature of Clifford circuits is that, by the Gottesman--Knill theorem, they can be efficiently simulated on a classical computer~\cite{gottesman_heisenberg_1999}. Clifford circuits alone are therefore of limited computational interest.

Nevertheless, quantum circuits often contain large Clifford subcircuits, and although these cannot provide a quantum advantage on their own, they play an important role in many applications. Examples include quantum error correction~\cite{fowler_surface_2012}, randomized benchmarking protocols~\cite{knill_randomized_2008, magesan_scalable_2011} and quantum state distillation~\cite{bravyi_universal_2005}.

Clifford circuit optimization has been studied extensively. Its main motivation is to make Clifford circuits as compact as possible. This is especially important for noisy intermediate-scale quantum (NISQ) devices, where reducing the circuit size is one of the main strategies for lowering error rates. However, the task is far from easy, as Clifford circuit optimization is NP-hard~\cite{jiang_optimal_2020}. The metrics widely used in Clifford circuit optimization are the CNOT count and the CNOT depth, since two-qubit CNOT gates are typically much more error-prone than single-qubit gates. 

Several approaches have been proposed for Clifford circuit optimization. The first, which is the strategy adopted in this paper, is to convert a Clifford circuit into a Clifford tableau and then synthesize a more compact circuit from that tableau. The second is to convert the Clifford circuit into a canonical form and then back into a more compact circuit. Several canonical forms for Clifford circuits are known, such as 
H-C-P-C-P-C-H-P-C-P-C~\cite{aaronson_improved_2004}, 
C-P-C-P-H-C-P-C-P~\cite{maslov_shorter_2018}, 
C-CZ-P-H-P-CZ-C~\cite{maslov_shorter_2018}, 
H-S-CZ-C-H-CZ-S-H~\cite{duncan_graph-theoretic_2020} and 
C-CZ-P-H-CZ-P-H~\cite{bataille_reduced_2021}, where H, C, P and CZ denote layers of Hadamard, CNOT, phase and controlled-$Z$ gates, respectively. For example, Duncan et al.~\cite{duncan_graph-theoretic_2020} propose an algorithm based on the ZX-calculus that synthesizes a Clifford circuit in the canonical form H-S-CZ-C-H-CZ-S-H. The algorithm is implemented in the TKET and PyZX frameworks.

The third approach is to compute, by brute force, optimal circuits for all Clifford operators on up to four qubits~\cite{kliuchnikov_optimization_2013} and to use the resulting database for peephole optimization. Optimal circuits have since been found even for six-qubit Clifford tableaus~\cite{bravyi_6-qubit_2022}. Other peephole optimization methods also exist; for example, Fagan and Duncan~\cite{fagan_optimising_2019} optimize Clifford circuits with a pattern-matching algorithm based on the ZX-calculus, which is implemented in TKET.

The remainder of the paper is structured as follows. Section~2 briefly describes Clifford tableaus and existing algorithms to synthesize Clifford circuits from them. Section~3 presents the idea of the novel algorithm. Section~4 benchmarks our algorithm against previous algorithms. Finally, Section~5 discusses the key findings of the study.

\section{Preliminaries and related work}

\subsection{Clifford tableaus}

Early studies focused on methods for simulating Clifford circuits on classical computers. For this purpose, Aaronson and Gottesman introduced the tableau formalism~\cite{aaronson_improved_2004}. A Clifford tableau on $n$ qubits consists of $2n$ rows, each containing a Pauli string of length $n$ and a sign (phase) bit. Half of the rows are destabilizers and the other half are stabilizers.

\begin{figure}
    \centerline{
    \includegraphics[width=0.30\textwidth]{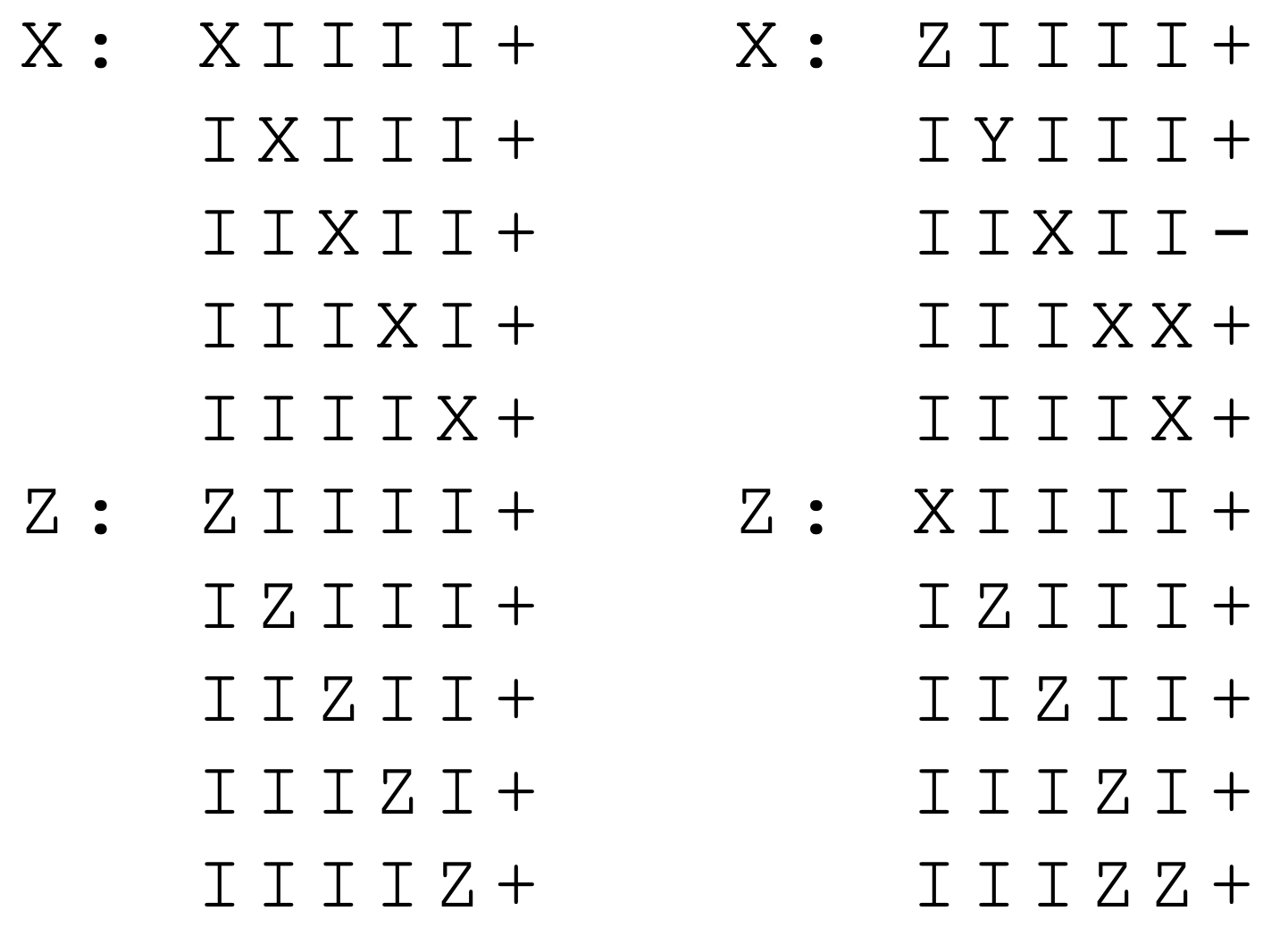}}
    \caption{Left: the identity Clifford tableau. Right: the identity tableau after applying the gates $H(0)$, $S(1)$, $S(2)$, $S(2)$ and $\mathrm{CNOT}(3,4)$. The first five rows are destabilizer rows (marked with $X$) and the remaining rows are stabilizer rows (marked with $Z$).}
    \label{fig:tableau}
\end{figure}

The empty Clifford circuit is represented by the identity tableau, in which the destabilizer row $i$ contains a Pauli string with $X$ in column $i$ and $I$ in all other columns. Similarly, the stabilizer row $i$ contains a Pauli string with $Z$ in column $i$ and $I$ in all other columns (Fig.~\ref{fig:tableau}). All destabilizer rows commute with each other, and all stabilizer rows commute with each other. Destabilizer row $i$ anticommutes with stabilizer row $i$ and commutes with all other stabilizer rows.

There are simple rules for adding the $H$, $S$, $V$ and CNOT gates to a tableau. For every row, the $S$ gate adds (modulo 2) the $X$ component of the column on which it acts to the $Z$ component of the same column. Thus, if the column holds $X$, it becomes $Y$, which has both an $X$ and a $Z$ component. The $S$ gate has no effect if the column holds $I$ or $Z$.

Similarly, the $V$ gate ($V=\sqrt{X}$) adds (modulo 2) the $Z$ component to the $X$ component, and the $H$ gate swaps the $X$ and $Z$ components. The CNOT gate adds (modulo 2) the $X$ component of the control qubit to the $X$ component of the target qubit, and the $Z$ component of the target qubit to the $Z$ component of the control qubit.

The sign of a row flips under the $H$ gate if both $X$ and $Z$ components are present before the operation. Under the $S$ gate, the sign flips if both components are present before the operation, and under the $V$ gate if both components are present after the operation. Under the CNOT gate, the sign flips if both qubits have both $X$ and $Z$ components either before or after the operation. A more detailed description of Clifford tableaus and of how gates act on them can be found in~\cite{aaronson_improved_2004}.

\subsection{Clifford tableau synthesis}

Several algorithms exist for synthesizing a Clifford circuit from a Clifford tableau. Van den Berg~\cite{van_den_berg_simple_2021} briefly describes such a strategy as part of an algorithm for sampling random Clifford circuits. The synthesis is based on reducing pairs of stabilizer and destabilizer rows, together with their columns, to the identity one by one; in other words, the qubits are disentangled one at a time. The algorithm first selects the row pair to be reduced, then reduces the destabilizer row to the identity, and finally reduces the stabilizer row. Once all rows have been processed, the tableau is the identity. The algorithm is implemented in the Stim library.

Bravyi et al.~\cite{bravyi_clifford_2021} also use a qubit-by-qubit reduction algorithm, similar to that of~\cite{van_den_berg_simple_2021}, to synthesize an initial Clifford circuit from a Clifford tableau. The row pair to be reduced is the one with the lowest reduction cost. Their algorithm partially reduces the stabilizer and destabilizer rows simultaneously (anticommuting columns, and commuting columns without $I$ operators). The circuit is then optimized by template matching and symbolic peephole optimization. This algorithm is implemented in Qiskit.

Aaronson and Gottesman~\cite{aaronson_improved_2004} propose a method that synthesizes a Clifford tableau into the canonical form H-C-P-C-P-C-H-P-C-P-C. The algorithm has 11 stages, one for each layer. Each stage transforms the tableau in a specific way, ending with the identity tableau. The algorithm is implemented in Qiskit.

Brugière et al.~\cite{brugiere_graph-state_2025} present an algorithm that converts a Clifford circuit into a Clifford tableau, which is then turned into a symmetric Boolean matrix describing the tableau (up to a layer of Hadamard gates). The resulting circuit is derived from this matrix using an algorithm for the syndrome decoding problem. This algorithm is implemented in the Rustiq library.

Another approach is to use a SAT solver to find an optimal circuit for a given Clifford tableau~\cite{peham_depth-optimal_2023, shaik_cnot-optimal_2025}. Unlike the algorithms mentioned above, which are heuristic and do not guarantee a minimal circuit implementation, these methods yield optimal circuits. They have been shown to work for circuits with few qubits, or as peephole optimization within larger, possibly non-Clifford, circuits. The method of~\cite{peham_depth-optimal_2023} is implemented in the MQT framework and that of~\cite{shaik_cnot-optimal_2025} in Q-Synth. The drawback of these approaches is their very long running time even for a modest number of qubits, which makes them impractical for larger circuits.

Reinforcement learning has also been used to synthesize Clifford circuits from Clifford tableaus, both for fully connected architectures~\cite{yeung_equivariant_2026} and for more restricted architectures~\cite{kremer_practical_2024}.

\subsection{Architecture-aware algorithms}

A limitation of the algorithms described above is that they assume a fully connected quantum device, that is, that a two-qubit gate can be applied to any pair of qubits. In practice, this is usually not possible, for example on superconducting devices.

To adapt the resulting circuit to the target architecture, additional transpilation passes are needed, which usually introduce additional CNOT gates. This is often referred to as the qubit routing problem. The traditional approach is to insert SWAP gates so that the qubits of each two-qubit gate become neighbors.

The current state-of-the-art fully architecture-aware Clifford tableau synthesis algorithm is that of Winderl et al.~\cite{winderl_architecture-aware_2024}. It builds on the ideas of~\cite{van_den_berg_simple_2021} but produces only CNOT gates that are allowed by the target architecture. Consequently, no additional transpilation pass is needed to adapt the circuit to the target architecture.

The idea is to reduce the Clifford tableau to the identity tableau by disentangling the qubits one by one. First, a pivot qubit is selected for disentangling such that its removal does not disconnect the connectivity graph of the remaining qubits. Then, both the stabilizer row and the destabilizer row of that qubit are transformed so that each contains only a single non-identity component ($X$ in the destabilizer row and $Z$ in the stabilizer row) in the column corresponding to the pivot qubit. Finally, the pivot qubit is removed from the connectivity graph. Steiner trees are used both to find an efficient way of reducing a row to the identity and to select the pivot qubit.

\section{Methods}

We developed a novel algorithm for architecture-aware synthesis of Clifford tableaus, which we call Pairwise Architecture-aware Clifford Synthesis (PACS) (Algorithms~\ref{alg:pacs} and~\ref{alg:reduce}). It is based on the same disentangling process as those of van den Berg~\cite{van_den_berg_simple_2021}, Bravyi et al.~\cite{bravyi_clifford_2021} and Winderl et al.~\cite{winderl_architecture-aware_2024}. The algorithm has two versions: one reduces the tableau to the identity tableau, and the other reduces it to a permutation tableau. In the latter case, the qubits must be permuted before the synthesized circuit.

\begin{algorithm}
\caption{PACS algorithm}
\label{alg:pacs}
\begin{algorithmic}[1]
\REQUIRE Clifford tableau $T$ on $n$ qubits; connectivity graph $G=(V,E)$ with $|V|=n$; flag $\mathit{perm}$
\ENSURE Clifford circuit $C$ and qubit permutation $\pi$ such that $C$, applied after permuting the qubits by $\pi$, implements $T$
\STATE $C \gets$ empty circuit
\STATE $R \gets \{0,\dots,n-1\}$ \COMMENT{row pairs not yet reduced}
\STATE Compute $d_G(u, v)$ for all $u, v \in V(G)$ \COMMENT{all-pairs shortest-path distances}
\WHILE{$R \neq \emptyset$}
    \STATE $w(r') \gets |\{\, j : T^{\mathrm{S}}(r', j) \neq I \lor T^{\mathrm{D}}(r', j) \neq I \,\}|$ \\ \hspace{4em}  for all $r' \in R$ \COMMENT{row scores}

    \STATE $Q' \gets$ non-cutting vertices of $G$
    \STATE $Q' \gets \operatorname*{arg\,max}_{v \in Q'} \sum_{u \in V(G)} d_G(v, u)$
    \IF{$\mathit{perm}$}
        \STATE $K \gets \{\, (q', r') \in Q' \times R :$ \\ \hspace{2em} $T^{\mathrm{S}}(r', q') \neq I \lor T^{\mathrm{D}}(r', q') \neq I \,\}$
        \STATE $(q, r) \gets$ an arbitrary element of \\ \hspace{2em} $\operatorname*{arg\,min}_{(q', r') \in K} w(r')$
    \ELSE
        \STATE $q \gets$ an arbitrary element of $\operatorname*{arg\,min}_{q' \in Q'} w(q')$
        \STATE $r \gets q$
    \ENDIF
    \STATE $\textsc{ReduceRowPair}(T, C, r, q, G)$
    \STATE $\pi(r) \gets q$; \quad $R \gets R \setminus \{r\}$; \quad $G \gets G - q$
\ENDWHILE
\STATE Add single-qubit gates to $C$ to correct the signs of $T$.
\RETURN $C, \pi$
\end{algorithmic}

\medskip
\begin{algorithmic}[1]
\item[] \hspace{-\algorithmicindent}\textbf{procedure} $\textsc{ReduceRowPair}(T, C, r, q, G)$
\STATE $G' \gets G$
\STATE $U \gets$ non-cutting vertices of $G'$
\STATE $J \gets \{\, c \in V(G') \setminus \{q\} : T^{\mathrm{S}}(r, c) = I \land T^{\mathrm{D}}(r, c) = I \,\}$
\WHILE{$U \cap J \neq \emptyset$}
    \STATE $c \gets$ arbitrary element of $U \cap J$
    \STATE $G' \gets G' - c$; \quad $J \gets J \setminus \{c\}$
    \STATE $U \gets$ non-cutting vertices of $G'$
\ENDWHILE
\STATE $d(v) \gets 0$ for all $v \in V$ \COMMENT{estimated depth on qubit $v$}
\WHILE{$|V(G')| > 1$}
    \STATE $Q' \gets (\text{non-cutting vertices of } G') \setminus \{q\}$
    \FORALL{$q' \in Q'$}
        \STATE $L(q') \gets \textsc{GatesToClearColumn}(T, G', r, q')$
    \ENDFOR
    \STATE $P \gets \operatorname*{arg\,min}_{q' \in Q'} \#_{\mathrm{CX}}\!\left(L(q')\right)$
    \STATE $p \gets$ an arbitrary element of $\operatorname*{arg\,min}_{p' \in P} d(p')$
    \STATE $(g_1, \dots, g_k) \gets L(p)$
    \FOR{$i = 1$ \TO $k$}
        \STATE Add gate $g_i^\dagger$ to tableau $T$
        \STATE $C \gets (g_i) \mathbin{\Vert} C$
    \ENDFOR
    \STATE $d(v) \gets d(v)+1$ for every qubit $v$ acted on by a CNOT gate in $(g_1, \dots, g_k)$    
    \STATE $G' \gets G' - p$
\ENDWHILE
\STATE Add single-qubit gates on $T$ and $C$ so that the destabilizer row holds $X$ and the stabilizer row holds $Z$ in column $q$
\end{algorithmic}

\end{algorithm}

\begin{algorithm}
\caption{\textsc{GatesToClearColumn}}
\label{alg:reduce}
\begin{algorithmic}[1]
\REQUIRE Clifford tableau $T$; connectivity graph $G$; row pair $r$; pivot column $p$
\ENSURE List of gates that changes the type of column $p$ of row pair $r$ to $I$
\STATE $t_1 \gets$ type of $T^{\mathrm{S}}(r,p)$ and $T^{\mathrm{D}}(r,p)$.
\STATE $p_2 \gets$ an arbitrary element of $N_G(p)$
\STATE $t_2 \gets$ type of $T^{\mathrm{S}}(r,p_2)$ and $T^{\mathrm{D}}(r,p_2)$.
\STATE $\tau \gets$ transitions from the decision rules for $(t_1, t_2)$
\IF{$\tau = \textsc{Nil}$}
\STATE $p_3 \gets$ an arbitrary element of $N_G(p_2) \setminus \{p\}$
\STATE $t_3 \gets$ type of $T^{\mathrm{S}}(r,p_3)$ and $T^{\mathrm{D}}(r,p_3)$.
\STATE $\tau \gets$ transitions from the decision rules for  $(t_1, t_2, t_3)$.
\ENDIF
\STATE $L \gets$ empty list of gates
\FOR{$i = 1$ \TO $|\tau|$}
    \STATE $g \gets$ the CNOT gate and the two single-qubit gates implementing transition $\tau[i]$, given the current operators in $T$
    \STATE $L \gets L \mathbin{\Vert} (g)$
\ENDFOR
\RETURN $L$
\end{algorithmic}
\end{algorithm}

\begin{figure}
    \centerline{
    \includegraphics[width=0.4\textwidth]{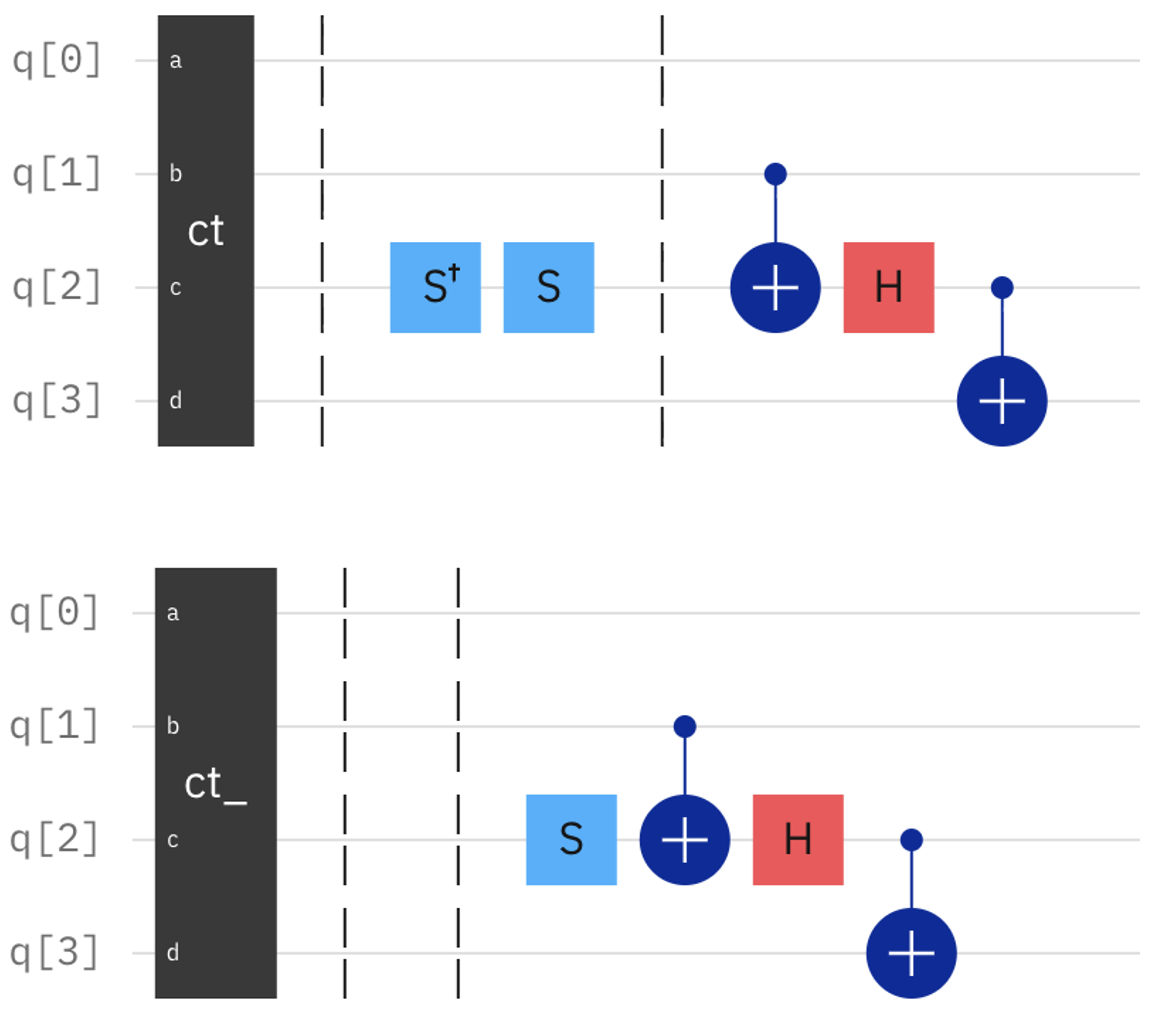}}
    \caption{Example of adding an $S$ gate and its inverse to the tableau and the circuit. First, $S^\dagger$ and $S$ are inserted after the tableau. This is possible because together they form the identity. Second, $S^\dagger$ is absorbed into the tableau and $S$ is prepended to the circuit.}
    \label{fig:adding_gate}
\end{figure}

The algorithm starts with a quantum circuit consisting of a single Clifford unitary (the unitary represented by the Clifford tableau) acting on all qubits. The objective is to reduce this unitary to the identity by adding gates after it. At each step, the algorithm inserts a Clifford gate and its inverse after the unitary and then absorbs the inverse gate into the unitary (Fig.~\ref{fig:adding_gate}). This is repeated until the unitary is the identity (or, when permutation is allowed, a permutation unitary).

The algorithm reduces the Clifford tableau to the identity tableau one row pair (a stabilizer row and its destabilizer row) and one column at a time. Once a row pair and column have been reduced, they can be ignored for the rest of the algorithm; the qubit corresponding to the column has then been disentangled and can be removed from the connectivity graph.

To choose the next column and row pair, the algorithm first identifies the set of non-cutting vertices of the remaining connectivity graph that have the largest sum of distances to the remaining qubits. This set forms the candidates for the column.

If permutation is allowed, the row pair and the column are selected jointly from all combinations in which the column belongs to this candidate set and the row pair has a non-identity operator in that column. Among these column--row pair combinations, the algorithm selects the one whose row pair has the fewest columns containing a non-identity operator in either row. This serves as a heuristic estimate of which row pair requires the fewest CNOT gates to be reduced. 

If permutation is not allowed, the column is selected from the same candidate set, and each candidate column is combined with the row pair corresponding to the same qubit. Among these combinations, the algorithm again selects the one whose row pair has the fewest columns containing a non-identity operator in either row.

A row pair is reduced so that the destabilizer row has $X$ in the chosen column and $I$ in all other columns. Similarly, the stabilizer row has $Z$ in the chosen column and $I$ in all other columns. 

To reduce a row pair, the algorithm first forms a subgraph of the remaining connectivity graph. The subgraph is pruned by repeatedly removing a non-cutting vertex whose column has the identity operator in both rows. This is continued until no such vertex remains. The chosen column is never removed.  

The row pair is reduced one column (the pivot column) at a time. A pivot column is cleared by turning the entries of both the stabilizer row and the destabilizer row in that column into $I$. Depending on the operators in the pivot column and its neighboring columns, this takes one to four CNOT gates and several single-qubit gates.

The pivot column is selected in three steps. First, we select the columns corresponding to non-cutting vertices of the subgraph, excluding the chosen column. Second, from these columns, the algorithm selects those that require the fewest CNOT gates to be cleared, as estimated by Algorithm~\ref{alg:reduce}. Note that this estimate considers only one neighboring column rather than all of them. Third, from the remaining candidates, the algorithm selects the column with the lowest estimated CNOT depth, approximated by the number of CNOT gates that have acted on its qubit while clearing the previous columns of this row pair. Remaining ties are broken arbitrarily.

\begin{figure}
    \centerline{
    \includegraphics[width=0.5\textwidth]{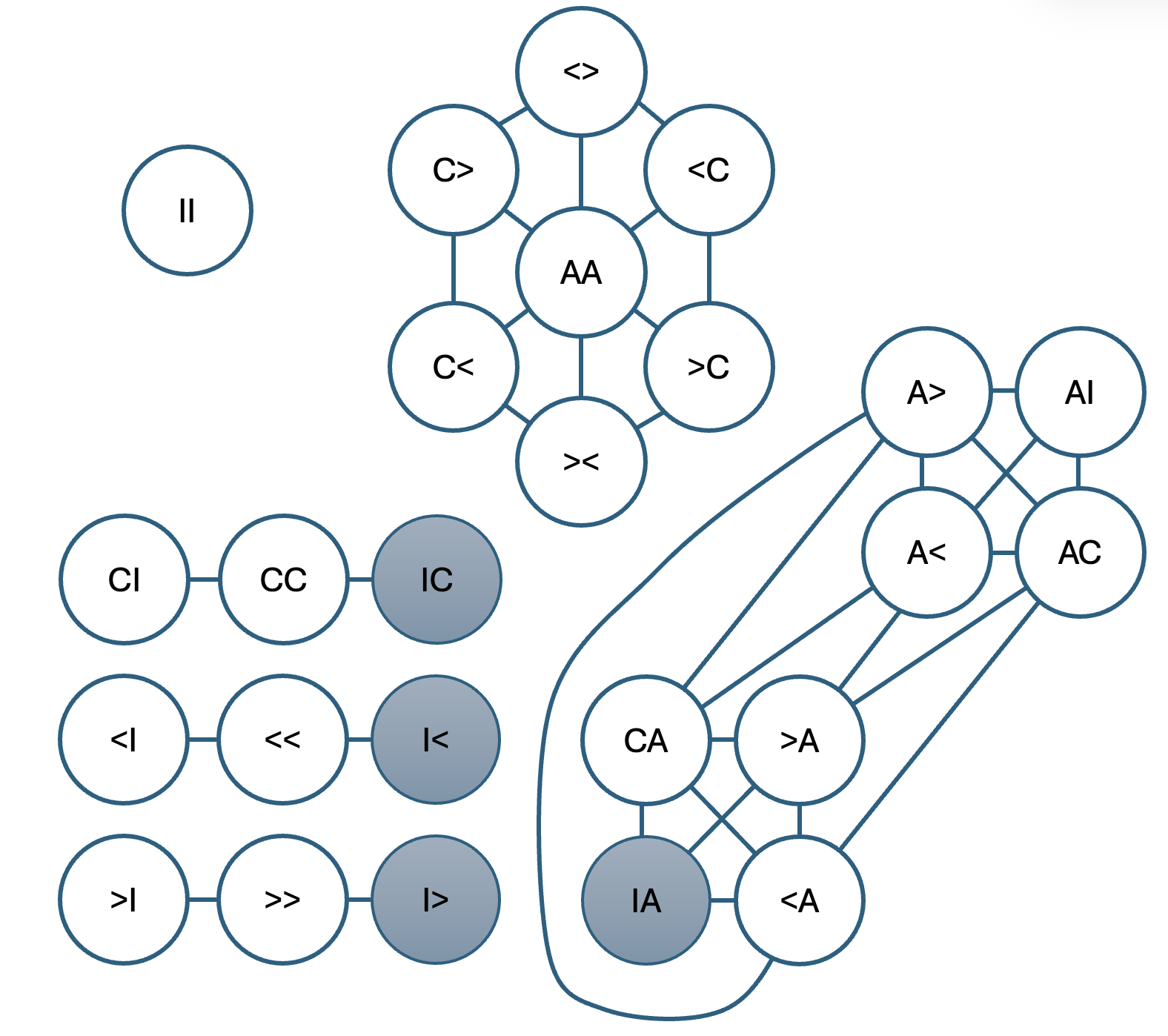}}
    \caption{All possible transitions between type pairs (pivot column and neighboring column). The first letter is the type of the pivot column and the second letter is the type of the neighboring column. An edge indicates that the type pair can be changed with one CNOT gate and two single-qubit gates. The objective is to change the type of the pivot column to $I$. From one group of type pairs, none of the target type pairs (gray nodes) can be reached. In these cases, three connected columns are needed.}
    \label{fig:transitions}
\end{figure}

To calculate how many CNOT gates are needed to clear one column of a row pair, we introduce a new column classification. The algorithm classifies columns into five types according to the operators of the row pair in that column. The first type ($I$) is a column in which both rows have the identity operator. The second type ($<$) is a column in which the destabilizer row has the $I$ operator but the stabilizer row has a non-identity operator. The third type ($>$) is the reverse of the second type. The fourth type ($A$) is a column in which both rows have non-identity operators that anticommute. The fifth type ($C$) is a column in which both rows have the same non-identity operator. The types of a pair of columns can be changed with one CNOT gate and a single-qubit gate on each column. All possible transitions are shown in Fig.~\ref{fig:transitions}. The objective is to change the type of the pivot column to $I$.

To clear the pivot column, the algorithm needs at least one neighboring column, and in some cases one additional column. The algorithm has built-in decision rules that specify the optimal transitions for each combination of column types (Table~\ref{tab:transition_examples}). When only two columns remain, the pivot column can always be cleared using these two columns alone: since the stabilizer and destabilizer rows anticommute, exactly one of the two columns is of type $A$, and every such type pair can be reduced to the identity with two columns.

\begin{table}[t]
    \centering
    \caption{Examples of decision rules for clearing the pivot column (first letter). Each transition ($\rightarrow$) uses one CNOT gate and single-qubit gates on both columns; the last type combination in each sequence is the target.}
    \label{tab:transition_examples}
    \begin{tabular}{lc}
        \toprule
        Transition sequence & CNOT count \\
        \midrule
        $CC \rightarrow IC$ & 1 \\
        $CA \rightarrow IA$ & 1 \\
        ${<}A \rightarrow IA$ & 1 \\
        $AC \rightarrow {<}A \rightarrow IA$ & 2 \\
        $AI \rightarrow AC \rightarrow {<}A \rightarrow IA$ & 3 \\
        $AA$: no two-column solution\textsuperscript{a} & --- \\
        $AAA \rightarrow C{<}A \rightarrow CCA \rightarrow ICA$\textsuperscript{b} & 3 \\
        \bottomrule
    \end{tabular}
    \par\smallskip
    {\footnotesize\raggedright
\textsuperscript{a}Not possible using only two columns; a third column is needed (the next row shows an example in which the third column is of type $A$).\par
    \textsuperscript{b}The transitions act on columns 1--2, 2--3 and 1--2, respectively.\par}
\end{table}

Each transition is then converted into a CNOT gate and a single-qubit gate on each of the two columns. The single-qubit gates depend on the current Pauli operators of the row pair in the two columns. For the first column, the single-qubit gate is $I$, $H$ or $V$; for the second column, it is $H$, $S$ or $V$. The CNOT gate is placed with the first column as the control qubit and the second column as the target qubit.

When only one non-identity column remains in the row pair, it is necessarily of type $A$, since the destabilizer row and the stabilizer row must anticommute. Appropriate single-qubit gates are then applied so that the stabilizer row holds the $Z$ operator and the destabilizer row holds the $X$ operator.

After all row pairs have been processed, single-qubit Pauli gates are added to correct the signs of the rows. The result is the identity tableau (or a permutation tableau, if permutation is allowed) followed by the synthesized Clifford circuit. The identity tableau can simply be removed, whereas a permutation tableau means that the qubits have to be permuted before the circuit. The permutation can be implemented by relabeling the qubits, so it requires no additional gates.

\begin{figure}[t]
    \centerline{
    \includegraphics[width=0.47\textwidth]{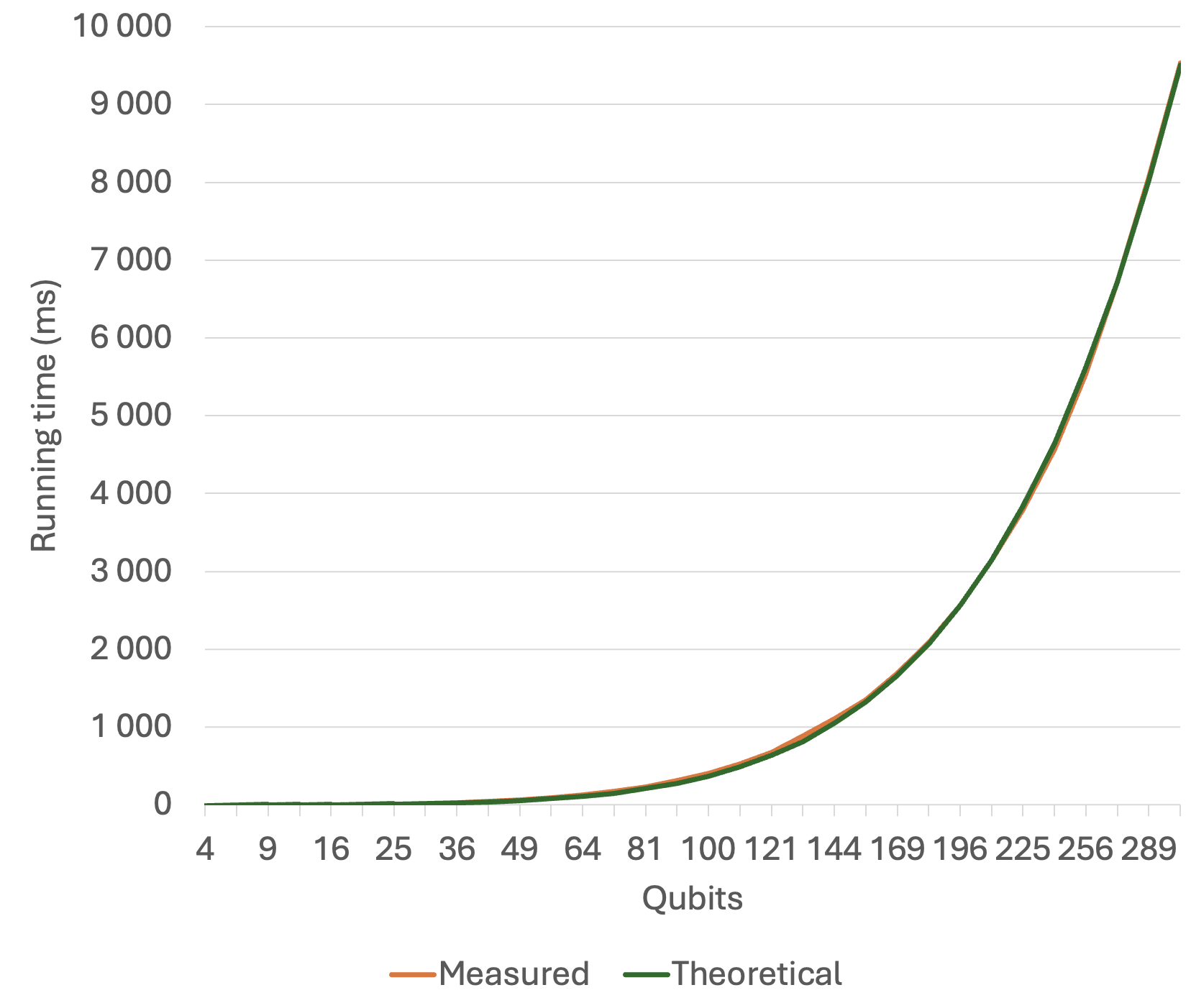}}
    \caption{Average running time of PACS (measured) and a fit of the form $a n^2 + b n^3$, with $a = 3\times10^{-3}$~ms and $b = 3.2\times10^{-4}$~ms (theoretical), where $n$ is the number of qubits. The two curves agree closely. The target architectures were square lattices, with 100 random Clifford tableaus for each size. The results were obtained on a MacBook Air with an M3 CPU and 16~GB of memory.}
    \label{fig:time_complexity}
\end{figure}

The total time complexity of PACS is $O(n^3 + n^2 m)$, where $n$ is the number of qubits and $m$ is the number of edges in the connectivity graph of the device. The algorithm reduces $n$ row pairs. For each row pair, selecting the row pair and the column takes $O(n^2)$ time, and reducing the row pair takes $O(n^2 + nm)$ time. Reducing a row pair starts with building the subgraph, which takes $O(n^2 + nm)$ time, since finding the non-cutting vertices of a graph takes $O(n + m)$ time and is repeated at most $n$ times. The reduction itself consists of at most $n$ column eliminations, each of which comprises a column selection step that takes $O(n + m)$ time (again dominated by finding the non-cutting vertices) and the column elimination itself, which takes $O(n)$ time. This scaling is also observed experimentally (Fig.~\ref{fig:time_complexity}).

The time complexity of $O(n^3 + n^2 m)$ means that if the number of edges in the connectivity graph grows linearly with the number of qubits, as in square lattices, the time complexity is $O(n^3)$. In the worst case, a fully connected graph, the time complexity is $O(n^4)$. However, on fully connected devices, architecture-aware synthesis is not needed, and architecture-agnostic algorithms can be used instead, so this worst case is of limited practical relevance. The other architecture-aware algorithm, that of Winderl et al.~\cite{winderl_architecture-aware_2024}, has a time complexity of $O(n^4)$ even on square lattices.

Our algorithm builds on the state-of-the-art architecture-aware algorithm of Winderl et al.~\cite{winderl_architecture-aware_2024}. The main difference is that a destabilizer row and its corresponding stabilizer row are reduced to the identity simultaneously, using decision rules based on a new column classification. In addition, our algorithm allows an initial permutation of the qubits, following the approach of Meijer-van de Griend~\cite{meijer-van_de_griend_dynamic_2023}.

\section{Results}

We compared our algorithm against six existing algorithms on the square lattice architecture, which is used in several superconducting quantum computers, such as IQM Emerald (54 qubits), IBM Nighthawk (120 qubits) and Google Willow (105 qubits).

For the Aaronson--Gottesman algorithm~\cite{aaronson_improved_2004}, we used the Qiskit implementation (referred to here as Qiskit-AG). After the tableau was synthesized into a circuit, the circuit was routed with the Qiskit SABRE algorithm at optimization level~3. Similarly, the Qiskit implementation was used for the algorithm of Bravyi et al.~\cite{bravyi_clifford_2021} (referred to here as Qiskit-B).

For the Fagan--Duncan algorithm~\cite{fagan_optimising_2019}, we used the TKET implementation (referred to here as TKET). First, the Clifford tableau was converted into a circuit with the Aaronson--Gottesman algorithm. Second, the circuit was optimized with the Fagan--Duncan algorithm. Third, the TK1 gates were converted into standard single-qubit Clifford gates. Finally, the circuit was routed with the standard TKET routing pass (\texttt{CXMappingPass}).

For the algorithm of van den Berg~\cite{van_den_berg_simple_2021}, we used the Stim implementation (referred to here as Stim). After the circuit was synthesized from the tableau, it was routed with the Qiskit SABRE algorithm at optimization level~3.

For the algorithm of Brugière et al.~\cite{brugiere_graph-state_2025}, we used the implementation of the Rustiq library (referred to here as Rustiq). After synthesis, the qubit phases were corrected, as the algorithm does not handle them, and routing was performed with Qiskit SABRE at optimization level~3.

For the algorithm of Winderl et al.~\cite{winderl_architecture-aware_2024}, we used the PauliOpt library implementation (referred to here as PauliOpt). Since this algorithm is architecture-aware, no separate routing pass was needed. The Python scripts for these benchmarks are available in a GitHub repository https://github.com/vuorenkoski/pacs.

The two SAT-based approaches were omitted because of their very long running times. However, we did run some tests with Q-Synth. We constructed a random 16-qubit Clifford tableau, synthesized a Clifford circuit with the Qiskit implementation of the algorithm of Bravyi et al.~\cite{bravyi_clifford_2021}, and routed the circuit to a $4\times4$ grid topology with the Qiskit SABRE algorithm. The circuit was then optimized with Q-Synth (the \texttt{cnot\_peephole\_synthesis} function). The optimization took 30 minutes and reduced the CNOT count by only 5--10\%.

\begin{figure}[t]
    \centerline{
    \includegraphics[width=0.5\textwidth]{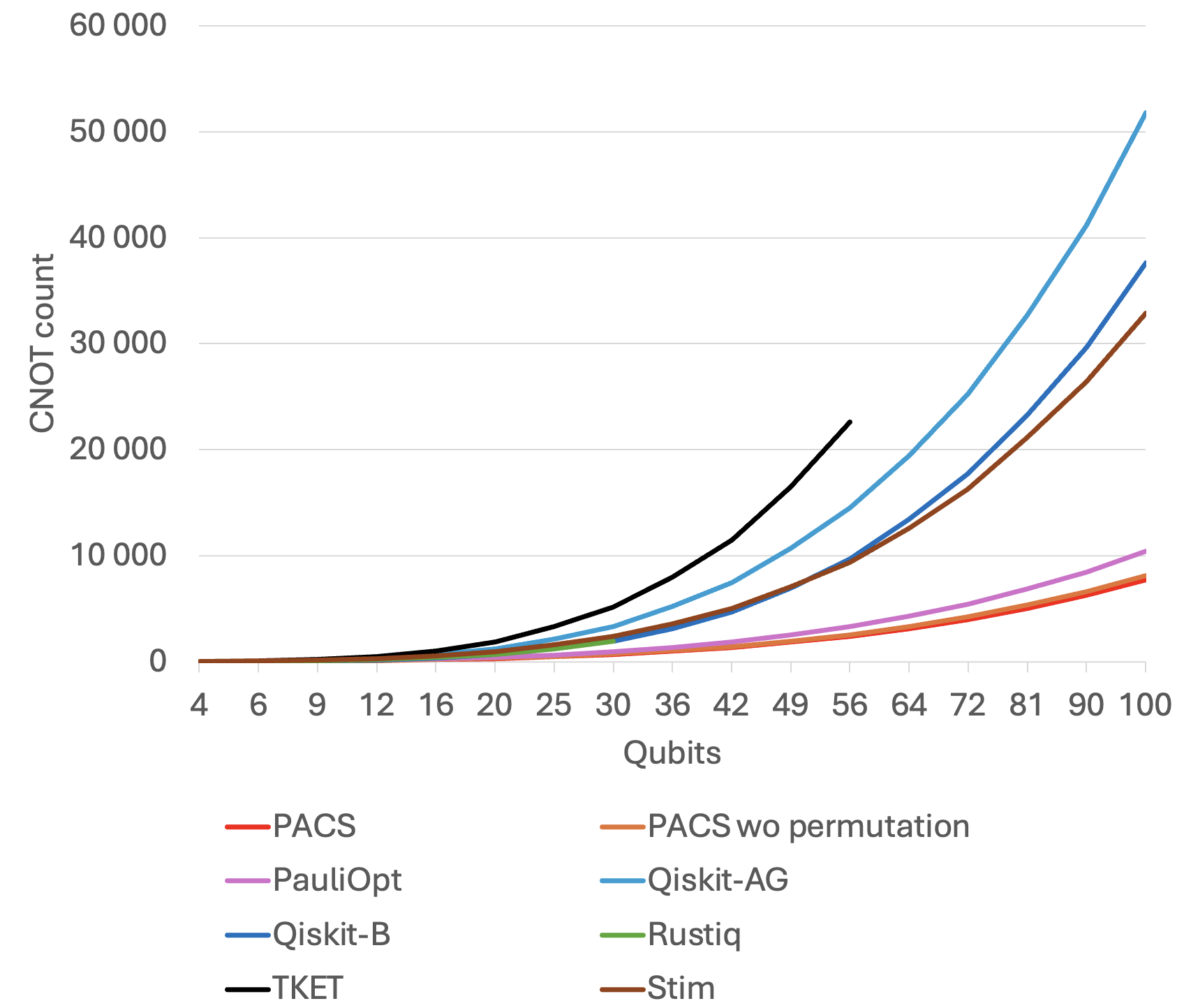}}
    \caption{CNOT count of the circuits produced by eight different algorithms. The target architectures were square lattices with 4--100 qubits.}
    \label{fig:count}
\end{figure}

\begin{figure}[t]
    \centerline{
    \includegraphics[width=0.5\textwidth]{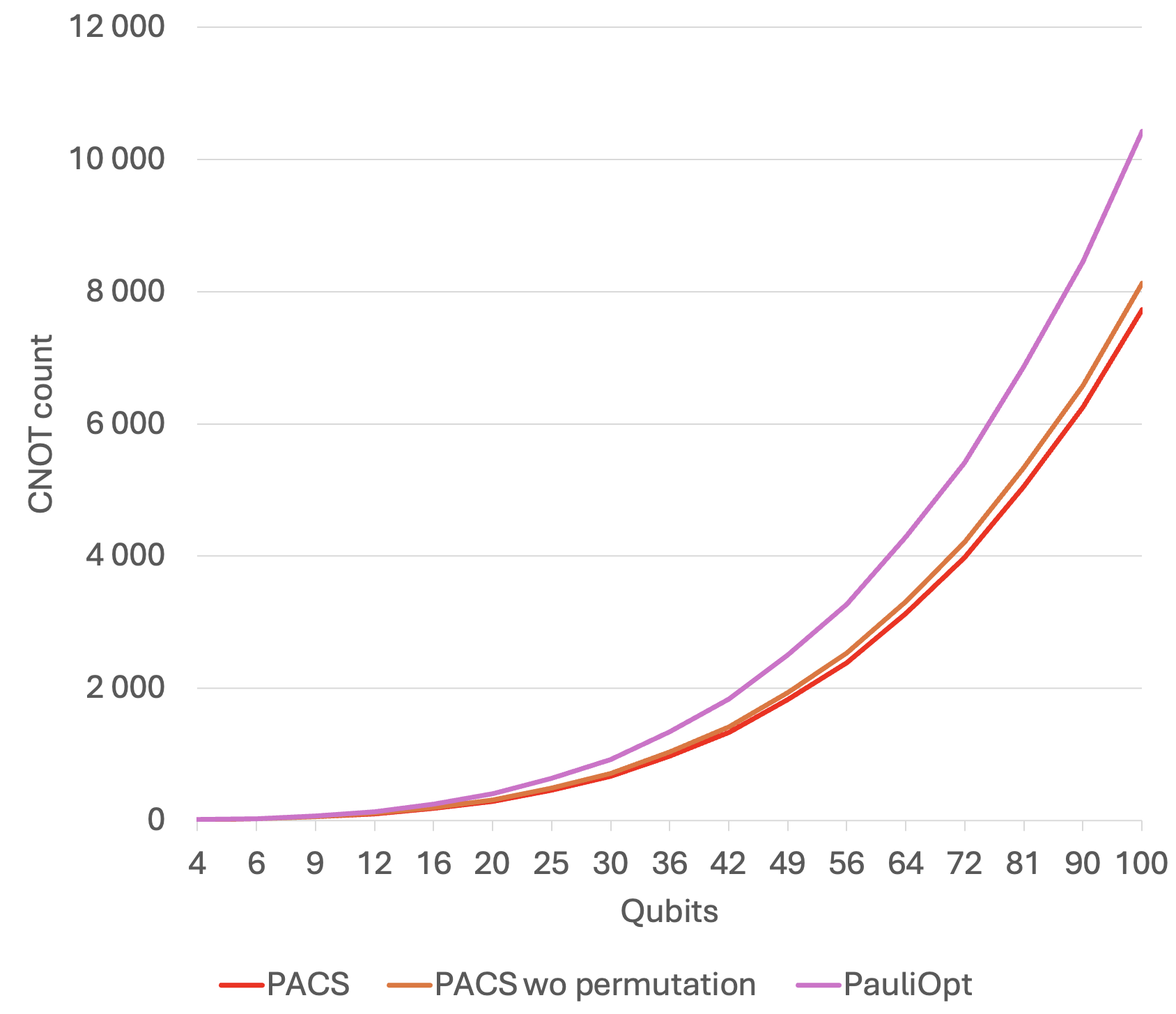}}
    \caption{CNOT count of the circuits produced by three architecture-aware algorithms. The target architectures were square lattices with 4--100 qubits.}
    \label{fig:count_a}
\end{figure}

\begin{figure}[t]
    \centerline{
    \includegraphics[width=0.5\textwidth]{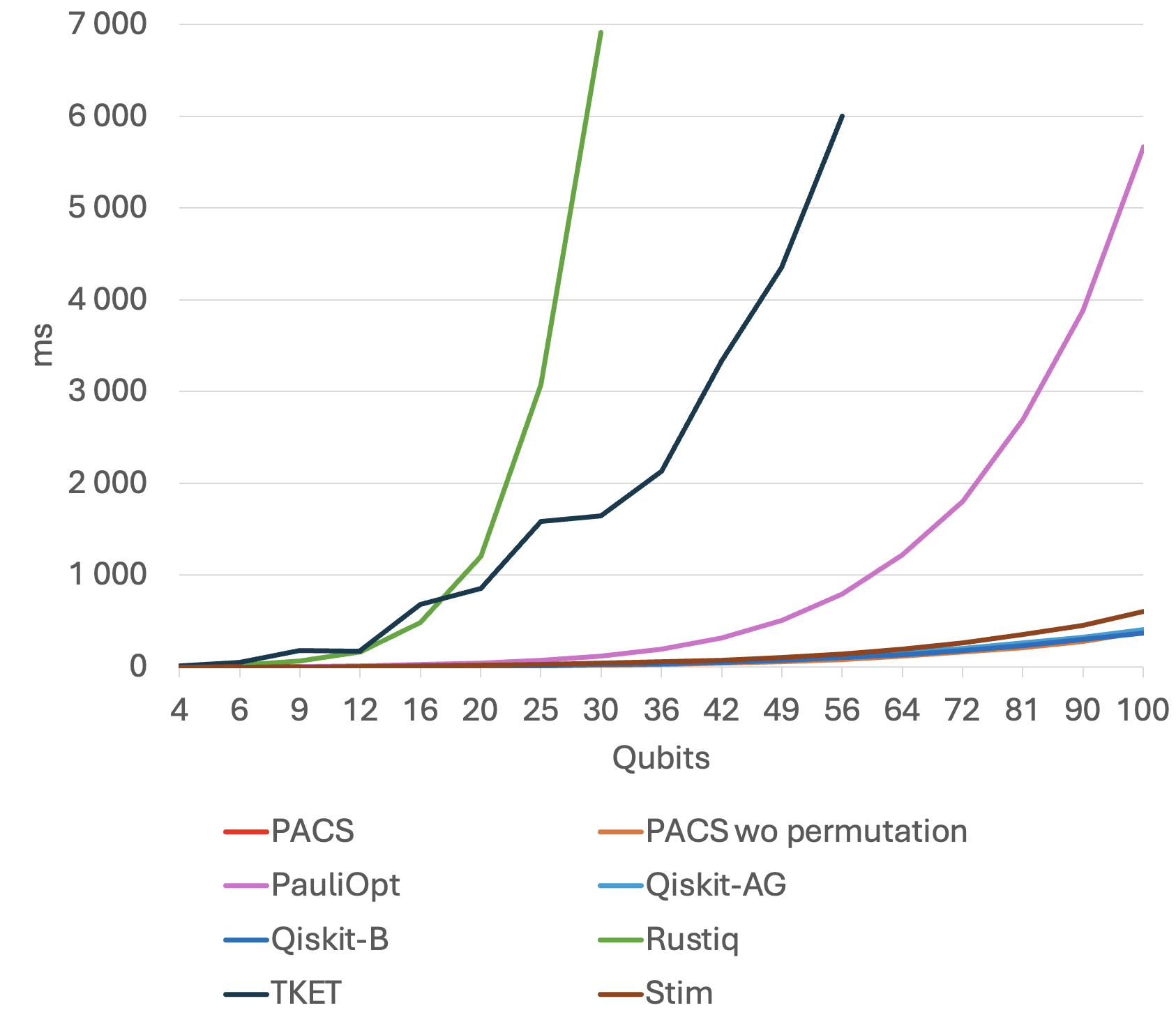}}
    \caption{Running times of eight different algorithms. The target architectures were square lattices with 4--100 qubits. The algorithms were run on a MacBook Air with an M3 CPU and 16~GB of memory.}
    \label{fig:time}
\end{figure}

For the benchmarks, we synthesized Clifford tableaus of 4--100 qubits, with 100 random Clifford tableaus for each size. The target architectures were square lattices of sizes $2\times2$, $2\times3$, $3\times3$, $3\times4$, $4\times4$, $4\times5$, $5\times5$, $5\times6$, $6\times6$, $6\times7$, $7\times7$, $7\times8$, $8\times8$, $8\times9$, $9\times9$, $9\times10$ and $10\times10$. The results presented here were obtained on a MacBook Air with an M3 CPU and 16~GB of memory. For two of the algorithms (TKET and Rustiq), the benchmarks had to be restricted to smaller lattice sizes because of their long running times (Fig.~\ref{fig:time}).

\begin{figure}[t]
    \centerline{
    \includegraphics[width=0.5\textwidth]{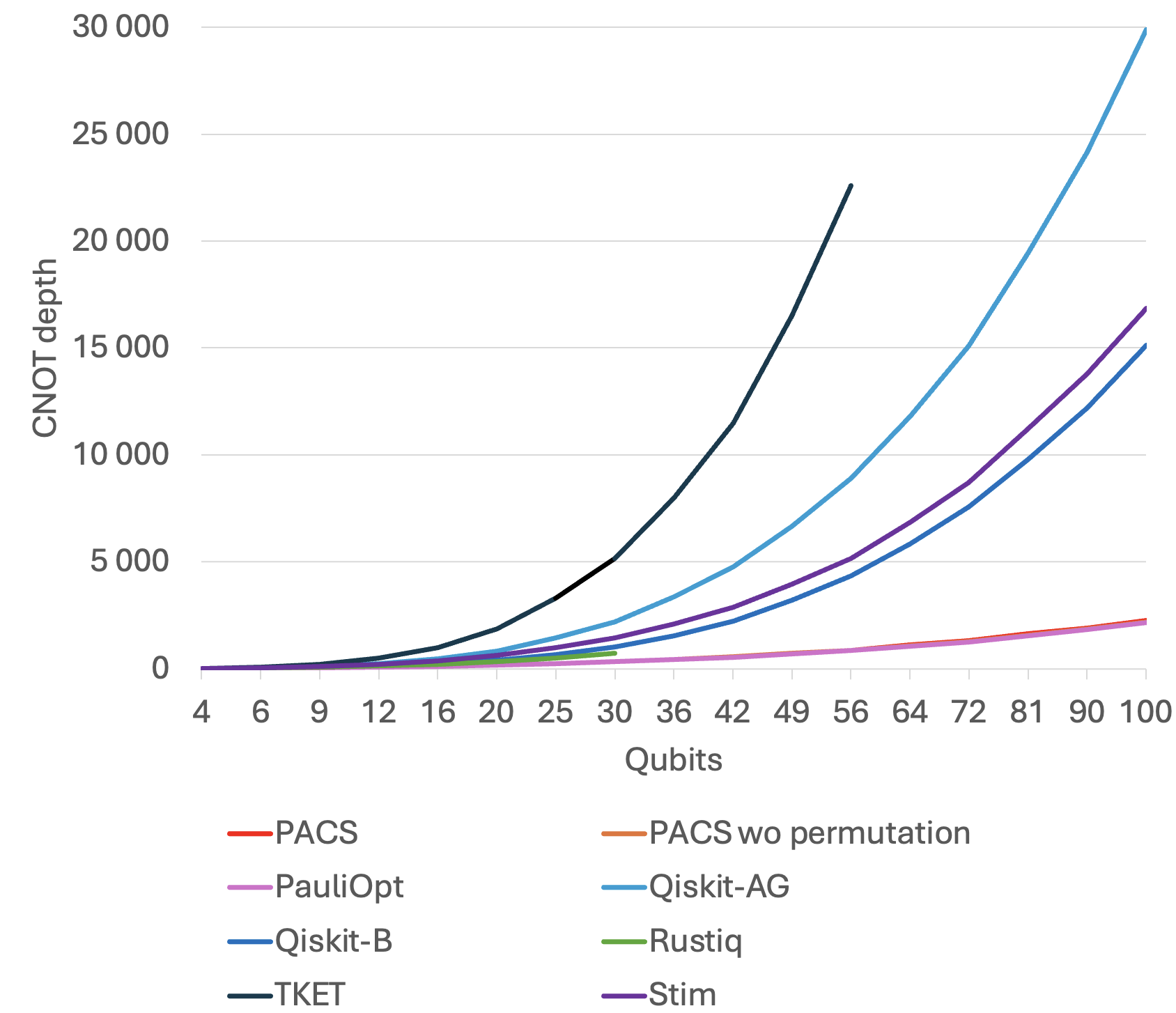}}
    \caption{CNOT depth of the circuits produced by eight different algorithms. The target architectures were square lattices with 4--100 qubits.}
    \label{fig:depth}
    \vspace{1em}
\end{figure}

\begin{figure}[t]
    \centerline{
    \vspace{1em}
    \includegraphics[width=0.5\textwidth]{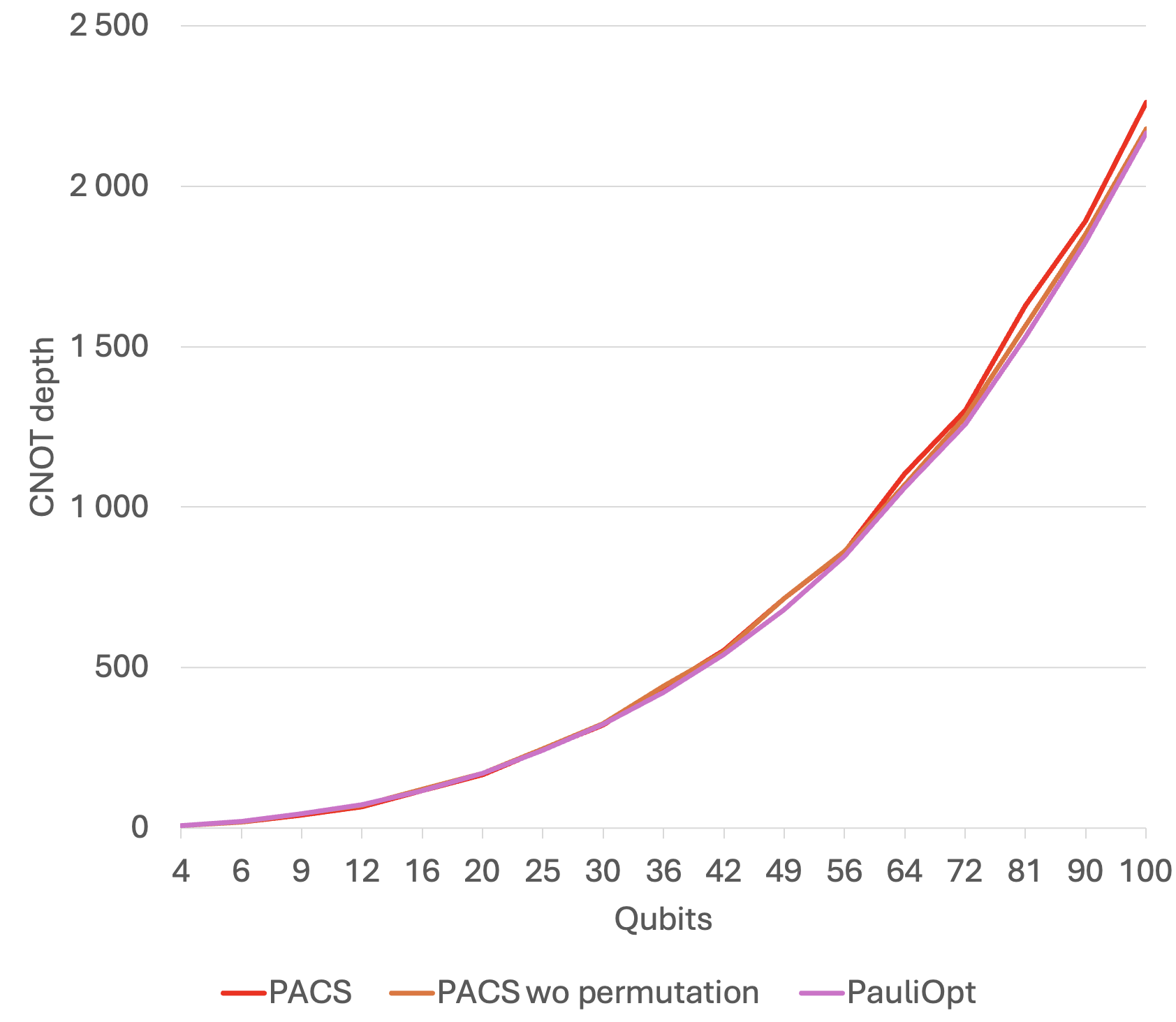}}
    \caption{CNOT depth of the circuits produced by three architecture-aware algorithms. The target architectures were square lattices with 4--100 qubits.}
    \label{fig:depth_a}
\end{figure}

The key performance indicators were the CNOT count and the CNOT depth. In terms of CNOT count, our algorithm performed much better than the architecture-agnostic algorithms Qiskit-AG, Qiskit-B, TKET and Rustiq (Fig.~\ref{fig:count}). For Clifford tableaus with more than 30 qubits, the architecture-agnostic algorithms produced several times more CNOT gates. Among the architecture-aware algorithms (Fig.~\ref{fig:count_a}), our algorithm produced fewer CNOT gates than PauliOpt: the permutation version of our algorithm produced 73--74\% of the CNOT gates produced by PauliOpt. The permutation version performed better than the non-permutation version, but the difference was modest.

\begin{figure}[t]
    \centerline{
    \includegraphics[width=0.5\textwidth]{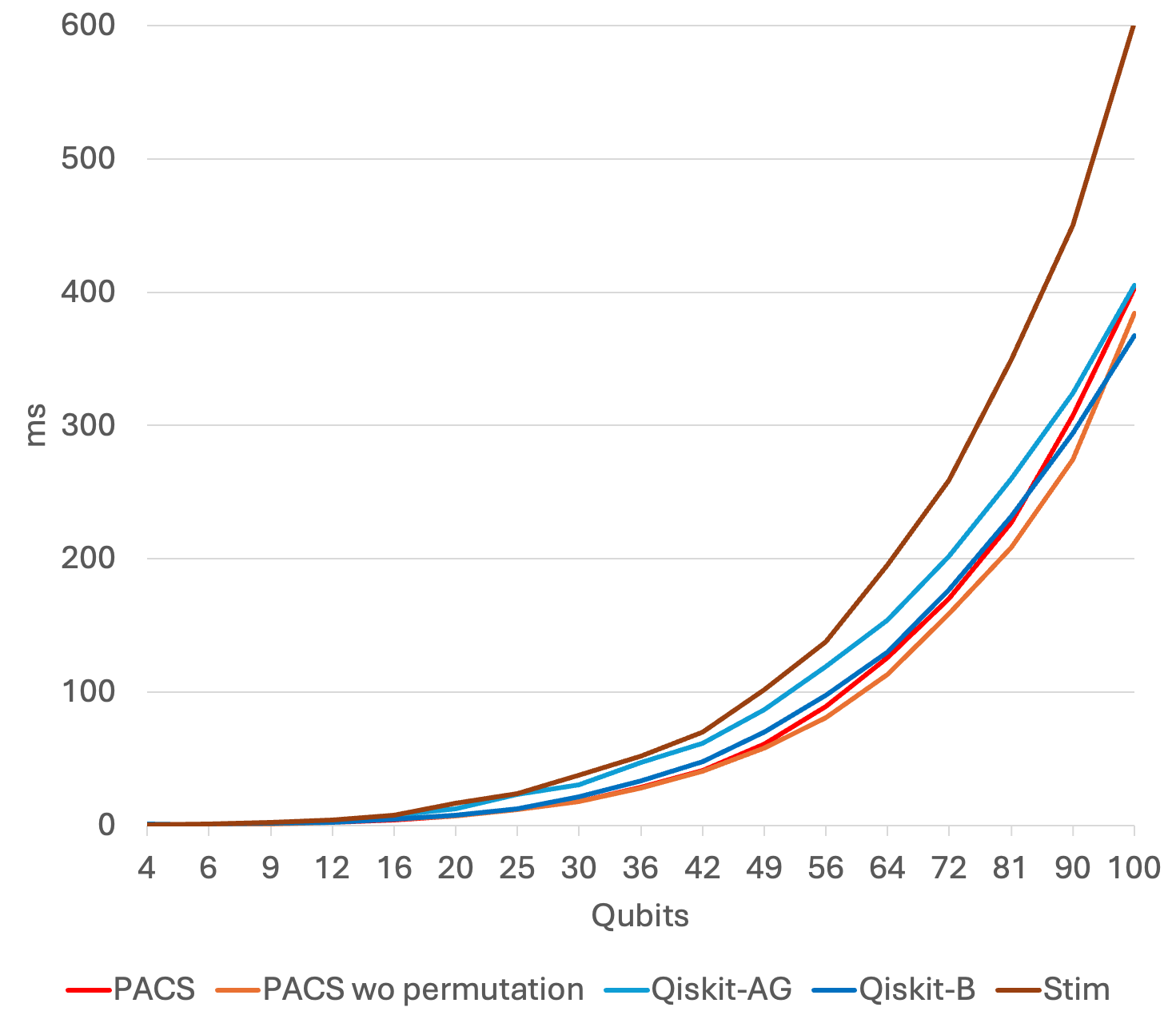}}
    \caption{Running times of five different algorithms. The target architectures were square lattices with 4--100 qubits. The algorithms were run on a MacBook Air with an M3 CPU and 16~GB of memory.}
    \label{fig:time_a}
\end{figure}

As with the CNOT count, the architecture-agnostic algorithms performed much worse than the architecture-aware algorithms in terms of CNOT depth (Fig.~\ref{fig:depth}). Among the architecture-aware algorithms (Fig.~\ref{fig:depth_a}), however, the CNOT depth results differed from the CNOT count results: PauliOpt achieved a slightly lower CNOT depth than the permutation version of our algorithm. For the largest Clifford tableaus, the CNOT depth produced by the permutation version of our algorithm was 104\% of that produced by PauliOpt. The difference between the non-permutation version of our algorithm and PauliOpt was much smaller. 

We also measured the running times of the algorithms (Fig.~\ref{fig:time}). The running times of Rustiq and TKET increased very steeply even at modest qubit counts, which is why we did not run these algorithms on larger Clifford tableaus. PauliOpt was also significantly slower than Qiskit-AG, Qiskit-B, Stim and both versions of our algorithm. Comparing these fastest algorithms (Fig.~\ref{fig:time_a}), only Qiskit-B was somewhat faster than our algorithm, and Stim was significantly slower. There was little difference between the two versions of our algorithm. For 100 qubits, the running time of Qiskit-B was 92\% of that of our algorithm. The complete benchmark results, including the average CNOT count, CNOT depth and running time for each algorithm and lattice size, are listed in Tables~\ref{tab:table1} and~\ref{tab:table2}.

We also compared PauliOpt and our algorithm at a much larger qubit count: 256 qubits on a $16\times16$ square lattice, using ten random Clifford tableaus. On average, our algorithm produced 51\,318 CNOT gates and took 5.5 seconds, whereas PauliOpt produced 67\,030 CNOT gates and took 187 seconds.

\begin{table*}[p]
    \caption{Average CNOT count, CNOT depth and running time of PACS (with and without permutation), PauliOpt and Qiskit-AG over 100 random Clifford tableaus per size. The target architectures were square lattices with 4--100 qubits.}
    \leftline{
    \includegraphics[width=1\textwidth]{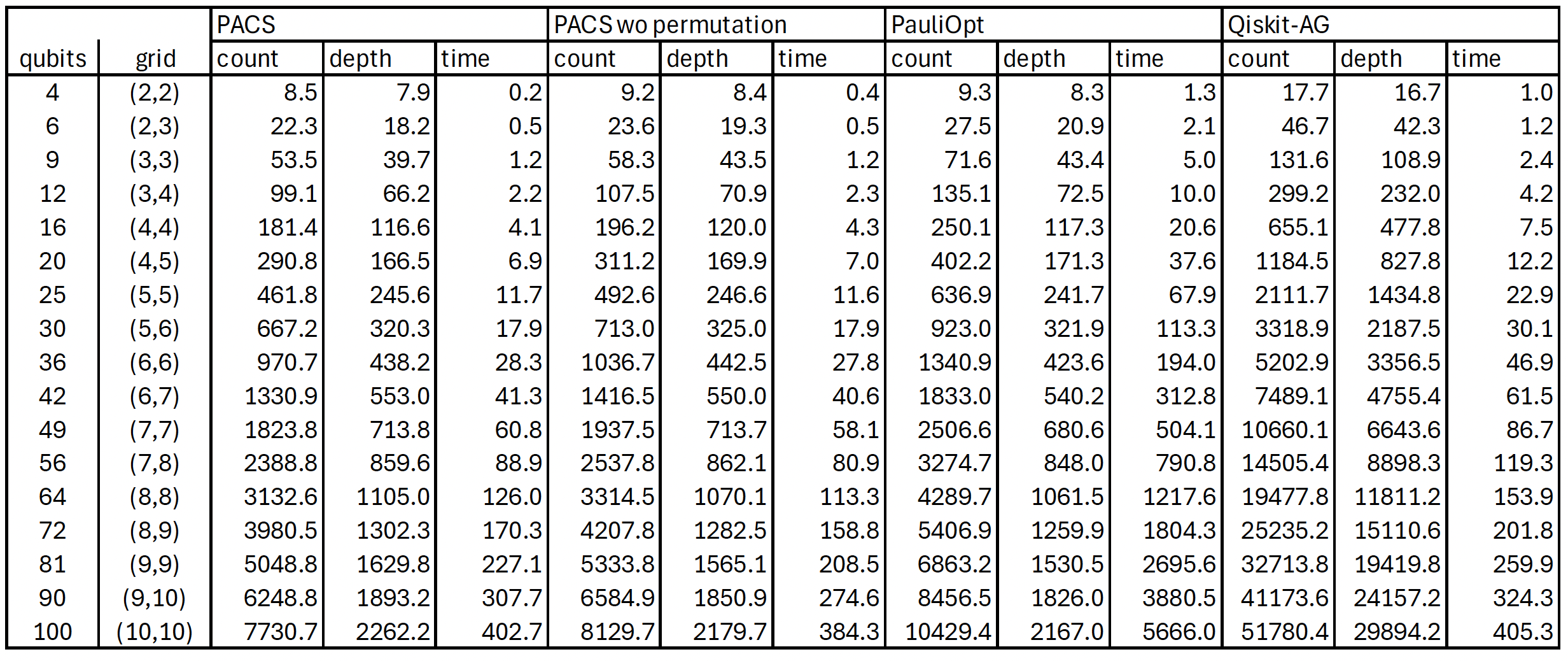}}
    \label{tab:table1}
\end{table*}
\begin{table*}[p]
    \caption{Average CNOT count, CNOT depth and running time of Qiskit-B, Rustiq, TKET and Stim over 100 random Clifford tableaus per size. The target architectures were square lattices with 4--100 qubits. For two of the algorithms (TKET and Rustiq), the benchmarks had to be restricted to smaller lattice sizes because of their long running times.}
    \leftline{
    \includegraphics[width=1\textwidth]{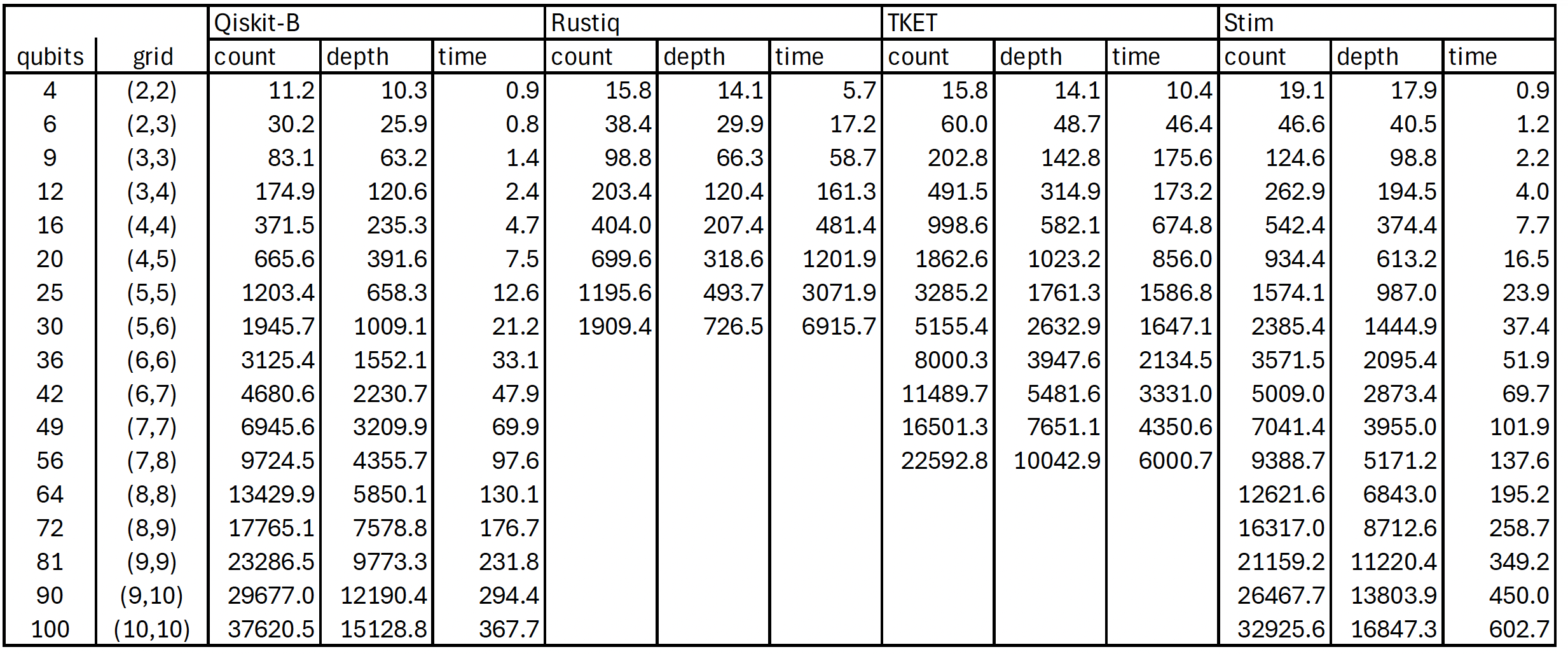}}
    \label{tab:table2}
\end{table*}
\afterpage{\clearpage}

\section{Discussion}

The importance of optimization in quantum circuit compilation has long been recognized, and optimization techniques and algorithms have been developed for many aspects of compilation. The main challenge is that optimization is a hard problem, and exact solutions are infeasible in practice except for circuits with only a few qubits. For this reason, considerable attention has been devoted to heuristic algorithms, and our work continues this tradition.

Many algorithms have been developed for synthesizing quantum circuits from Clifford tableaus. A major motivation behind them is the optimization of Clifford circuits, or of Clifford subcircuits within general quantum circuits. However, architecture-aware algorithms remain scarce, with that of Winderl et al.~\cite{winderl_architecture-aware_2024} being the current state of the art. Our results demonstrate that it is indeed beneficial to construct circuits that are adapted to the connectivity constraints from the outset, rather than relying on separate routing passes during compilation. The latter approach produced circuits with several times as many CNOT gates and a much greater CNOT depth for tableaus with more than 30 qubits.

Our new algorithm PACS performs significantly better than the previous architecture-aware algorithm in terms of both CNOT count and running time. However, PauliOpt achieved a lower CNOT depth than PACS, by about 4\% for the largest tableaus. We consider this a favorable trade-off. PACS is also substantially faster than PauliOpt. When the number of edges $m$ grows linearly with the number of qubits $n$, as on square lattices, its time complexity is $O(n^3)$, compared with $O(n^4)$ for PauliOpt~\cite{winderl_architecture-aware_2024}. In practice, PACS synthesized 256-qubit Clifford tableaus in 5.5~s on average, compared with 187~s for PauliOpt.

The main differences between our algorithm and the previous state-of-the-art algorithm are the simultaneous processing of stabilizer and destabilizer rows and the initial permutation of qubits. The algorithms also differ in how the row pair is selected, how the target column is selected, and how the row pair is processed. However, the results show that allowing permutation has only a minor effect on the CNOT count.

The algorithm presented here leaves room for improvement. At several points, PACS selects an arbitrary element from a set of equally good candidates (see Algorithms~\ref{alg:pacs} and~\ref{alg:reduce}). For example, several combinations of row pair and column may be equally good, as may several pivot columns, and the neighboring columns used to clear a pivot column are chosen without comparing the alternatives. More informed heuristics for these choices could further reduce both the CNOT count and the CNOT depth.

Such heuristics would need to look beyond the row pair currently being reduced. A choice affects not only how efficiently the current row pair is reduced but also the remaining row pairs, since every gate added to the tableau acts on all of its rows, not just the row pair being reduced. A gate sequence that is equally cheap for the current row pair may therefore leave the remaining rows easier or harder to reduce. Heuristics that take this into account, for example by evaluating a few candidate gate sequences against the remaining rows, could lead to more compact circuits. The drawback is that such heuristics would increase the running time, and possibly even the time complexity, of the algorithm, so their benefit must be weighed against the speed that is currently one of the main advantages of PACS.

\section*{Acknowledgment}
The author thanks the Quantum Doctoral Programme of the Finnish Ministry of Education and Culture for funding this research.

\section*{Data and code availability}
The specific codes (PACS and benchmarking scripts) supporting the findings of this study are openly available on GitHub at https://github.com/vuorenkoski/pacs.

\bibliographystyle{IEEEtran}
\bibliography{references}

\end{document}